\documentclass[preprint2,openany]{aastex7}

\shorttitle{SN Ia line edges in the MeV background}

\shortauthors{Khatiya et al.}

\graphicspath{{./}{figures/}}
\usepackage{graphicx}
\usepackage{tikz}
\usepackage{float}
\usepackage{amsmath}
\usepackage{subfigure}
\usepackage{xcolor}
\usepackage{soul}
\usepackage{mathtools}
\usepackage{environ}
\usepackage{multirow}
\usepackage{hyperref}
\NewEnviron{myequation}{%
\begin{equation}
\scalebox{1.1}{$\BODY$}
\end{equation}}
\newtagform{smalleqnum}[\small]{\small (}{)}

\setstcolor{red}
\begin{document}

\title{Signatures of Nucleosynthesis from Type Ia Supernovae in the MeV Background}

\author[0009-0002-2068-3411]{Nikita S. Khatiya}\email{nkhatiy@clemson.edu}\thanks{Email: nkhatiy@clemson.edu}
\affiliation{Department of Physics and Astronomy, Clemson University, Clemson, SC 29634, USA}

\author[0009-0003-8022-8151]{Dhruv S. Bal}\email{dbal@clemson.edu}
\affiliation{Department of Physics and Astronomy, Clemson University, Clemson, SC 29634, USA}

\author[0000-0002-8028-0991]{Dieter H. Hartmann}\email{hdieter@clemson.edu}
\affiliation{Department of Physics and Astronomy, Clemson University, Clemson, SC 29634, USA}

\author[0000-0002-1008-7686]{Lih-Sin The}\email{tlihsin@clemson.edu}
\affiliation{Department of Physics and Astronomy, Clemson University, Clemson, SC 29634, USA}

\author[0000-0002-3833-1054]{Yong Sheng}\email{sheng2@clemson.edu}
\affiliation{Department of Physics and Astronomy, Clemson University, Clemson, SC 29634, USA}

\author[0000-0002-6774-3111]{Christopher M. Karwin}\email{ckarwin@clemson.edu}
\affiliation{Department of Physics and Astronomy, Clemson University, Clemson, SC 29634, USA}

\author[0000-0002-6584-1703]{Marco Ajello}\email{majello@clemson.edu}
\affiliation{Department of Physics and Astronomy, Clemson University, Clemson, SC 29634, USA}


\begin{abstract}
Although Type Ia Supernova (SN Ia) are widely used as standard candles, the nature of their progenitors remains unclear. The progenitor channel guides the delay-time distribution (DTD), a key probe into these systems. We present a complementary approach to SN Ia rate measurement methods, based on nucleosynthesis signatures in the MeV background to constrain the nature of DTD. These signatures result from escaping $\gamma$-ray line emission produced in the decay of $^{56}$Ni during the explosion. The photons are modified by the star formation history, the cosmology, and the DTD, imprinting edge-like features in the SN Ia background. The onset of edges in the background spectrum aligns with the energies of the $\gamma$-ray emission lines. Further, we perform comprehensive modeling of key input parameters and demonstrate their impact on the background spectrum. For a power-law DTD model that captures a wide range of delays, we find that edge-like features retain higher spectral contrast and sharpness in populations dominated by longer delays than in those dominated by shorter delays, due to reduced low-redshift cosmological smearing. The sensitivity of these signatures to the DTD slope can serve as an auxiliary method for constraining progenitor properties. We simulate these edges as would be observed by the Compton Spectrometer and Imager mission. The simulation indicates that the predicted signal is suppressed by the instrumental background, making it challenging to deconvolve the edge-like features. Finally, we discuss the requirements for a next-generation detector to extract these signatures and elucidate the physics of SN Ia progenitors.    


\end{abstract}


\section{Introduction} \label{sec: intro}
The Grand Unified Photon Spectrum \citep{Ressell:1989rz} describes the energy contribution of extragalactic photons across the entire electromagnetic spectrum. The most underexplored energy range is the MeV background, due to past technological challenges and weak constraints from existing measurements. The most recent MeV background measurements were conducted by the Solar Maximum Monitor (SMM) Gamma Ray Spectrometer \citep{1981ApJ...244L.113C} and the Imaging Compton Telescope (COMPTEL), onboard the Compton Gamma-Ray Observatory (CGRO) \citep{1991AdSpR..11h.313S}. The SMM measurements were biased as it was mainly designed to observe the Sun's activity in the Ecliptic plane \citep{watanabe1996measurement, 2019BAAS...51c.290A}. COMPTEL was dominated by background below 4 MeV, leading to large systematic uncertainties \citep{2000AIPC..510..581W}. Furthermore, discrepancies are observed between the COMPTEL and SMM measurements, highlighting the need for improved background data, utilizing modern instruments such as the
Mini Astrophysical MeV Background Observatory (MAMBO) \citep{2022SPIE12181E..2LB}, the Compton Spectrometer and Imager (COSI) \citep{2024icrc.confE.745T}, and the All-sky Medium Energy Gamma-ray Observatory eXplorer (AMEGO-X) \citep{2022JATIS...8d4003C}.

The state-of-the-art studies reveal that the lower end of the MeV background, i.e., hard X-ray photons, is attributed to Seyfert galaxies \citep{2019ApJ...871..240A}, and blazars are the major contributors on the upper end \citep{2020ApJ...896....6M, 2025ApJ...994..156R}. The current known contributors to the MeV background include flat-spectrum radio quasars \citep{2022ApJ...940...77M}, Seyfert galaxies \citep{2019ApJ...871..240A}, supernovae \citep{2023ApJ...950...29A}, and kilonovae \citep{2020ApJ...892...45R}. Sources like radio-quiet AGN coronae \citep{2021NatCo..12.5615K}, radio galaxies \citep{2024ApJ...971...84K, 2025ApJ...993..190C}, and dark matter annihilation \citep{2011PhRvD..83l3513Z, 2015ApJ...800L..27A} are also proposed contributors. New measurements from upcoming missions will provide further robust constraints on the contributions of these source classes to the MeV background.

After accounting for all confirmed source contributors, the total MeV background model still falls short of the measurements  
\citep{2023ApJ...950...29A}. The next generation of MeV missions will be able to better constrain the contribution from known source classes and may discover new MeV emitters, thereby explaining the gap between models and observations. According to our current understanding, Type Ia SNe and core-collapse SNe are among the dominant source classes contributing to the MeV background, but there is no clear consensus on their relative contributions \citep{2016ApJ...820..142R, 2023ApJ...950...29A}. In this study, we focus particularly on the SN Ia population, due to their significant $\gamma$-ray output from the $^{56}$Ni radioactive decay chain. The thermonuclear explosion of a carbon-oxygen (CO) white dwarf ($\sim$1.4 M$_{\odot}$) produces  $\sim$0.5 $\mathrm{M_{\odot}}$ of $^{56}$Ni atoms \citep{1990ApJ...360..626B}. The subsequent radioactive decay chain, wherein $^{56}$Ni (lifetime of 8.8 days) $\to$ $^{56}$Co (lifetime of 111.3 days) $\to$ $^{56}$Fe, produces $\gamma$-ray lines with different yields during the explosion \citep{1994ApJS...92..527N}. Initially, the explosion is opaque for a few days, and once the emission becomes transparent, all the escaping $\gamma$ rays contribute to the $\gamma$-ray source spectrum. The recent observational signature of the $\gamma$-ray lines, specifically the $^{56}$Co line at 847 keV and its line broadening effect, was seen in Type Ia SN 2014J in M82 at $\sim$3 Mpc distance with SPI (SPectrometer on INTEGRAL) onboard INTEGRAL (International Gamma-Ray Astrophysics Laboratory) \citep{2014Natur.512..406C}. 

A cosmological accounting of the escaping $\gamma$ rays determines the contribution of these sources to the MeV background. This was first proposed by \citet{1969ApJ...158L..43C}. Originally, most of the extragalactic background contribution was thought to be explained by SN Ia \citep{1975ApJ...198..241C}. Later analysis clarified that this contribution was lower yet accounted for a dominant portion of the background when delay time, precise cosmology, updated SN Ia explosion models, measured rates, and star-formation models were used \citep{1999ApJ...516..285W, 2016ApJ...820..142R, 2023ApJ...950...29A}. Furthermore, hints of spectral features in the $\gamma$-ray background near 1 MeV have been reported in the literature. Historically, \citet{1969ApJ...158L..43C} first indicated that the cosmologically broadened $\gamma$-ray lines produced by the decay chain of SN Ia explosions could provide the rate of nucleosynthesis in the Universe, if high-resolution MeV observations were available. \citet{1993ApJ...403...32T} conducted the most detailed cosmological integration calculation, discussing spectral steps in the background between 0.1 and 1 MeV as hints of the turn-on time and rate evolution of SN Ia. With the inclusion of modern star formation histories and $\gamma$-ray line templates, \citet{1999ApJ...516..285W} explained that the $\gamma$-ray line broadening is a combined effect of Compton scattering in ejecta and redshift smearing. Also, this study highlighted that the MeV spectral edges could provide constraints on global iron synthesis, star formation rates, yields and lifetimes of SN Ia progenitors. \citet{2001PASJ...53..669I} studied the contribution of SN Ia to the background (10 \% of the observed flux from COMPTEL), and showed that the 847 keV line aligns with a spectral step in the diffuse $\gamma$-ray background.  

The advent of state-of-the-art MeV missions motivates us to revisit the study of spectral edges in the MeV background. They can provide enriching insights into the onset of nucleosynthesis, SN Ia rates and progenitors, and the cosmic star-formation history of the Universe, if high-spectral resolution observations are available with the requisite flux sensitivity. Given the important scientific implications of spectral steps in the background and the underexplored MeV regime, we study these nucleosynthetic signatures and their novel link to the delay time associated with the birth-to-merger of SN Ia progenitor systems. This work demonstrates how residual $^{56}$Ni/$^{56}$Co line-structure can probe the cosmic SNIa population via DTD rather than refining the previous SNIa background contribution predictions \citep{2016ApJ...820..142R, 2023ApJ...950...29A}. We also further investigate the possibility of observing these fingerprints with the COSI mission, given its high energy resolution. 

Our analysis proceeds as follows. Section \ref{sec: Methodology} provides a detailed description of the methodology. The main
results are presented in Section \ref{sec: Results}. Simulation results for the spectral edges with COSI are covered in
Section \ref{sec: COSI_sim}. Finally, Section \ref{sec: Discussion & Conclusion} gives our discussion and
conclusions. Throughout this analysis we use the cosmic concordance cosmology: $\mathrm{H_0}$ = 70 $\mathrm{km\ s^{-1}\ Mpc^{-1}}$, $\Omega_{\mathrm{m0}}$ = 0.3, and $\Omega_{\Lambda0}$ = 0.7 \citep{2014ARA&A..52..415M}.

\section{Methodology} 
\label{sec: Methodology}
\subsection{Ingredients} \label{ssec: Ingredients}
To calculate the SN Ia differential flux ($\mathrm{ph \ cm^{-2} \ s^{-1} \ MeV^{-1} \ sr^{-1}}$) that indicates the presence of nucleosynthesis signatures, we require an SN Ia source spectrum template, star-formation model, assumed cosmology, and delay-time distribution (DTD) models. 
\subsubsection{SNIa Source Template} \label{sssec: SSS}
\begin{figure}
    \centering
    \includegraphics[width=\columnwidth]{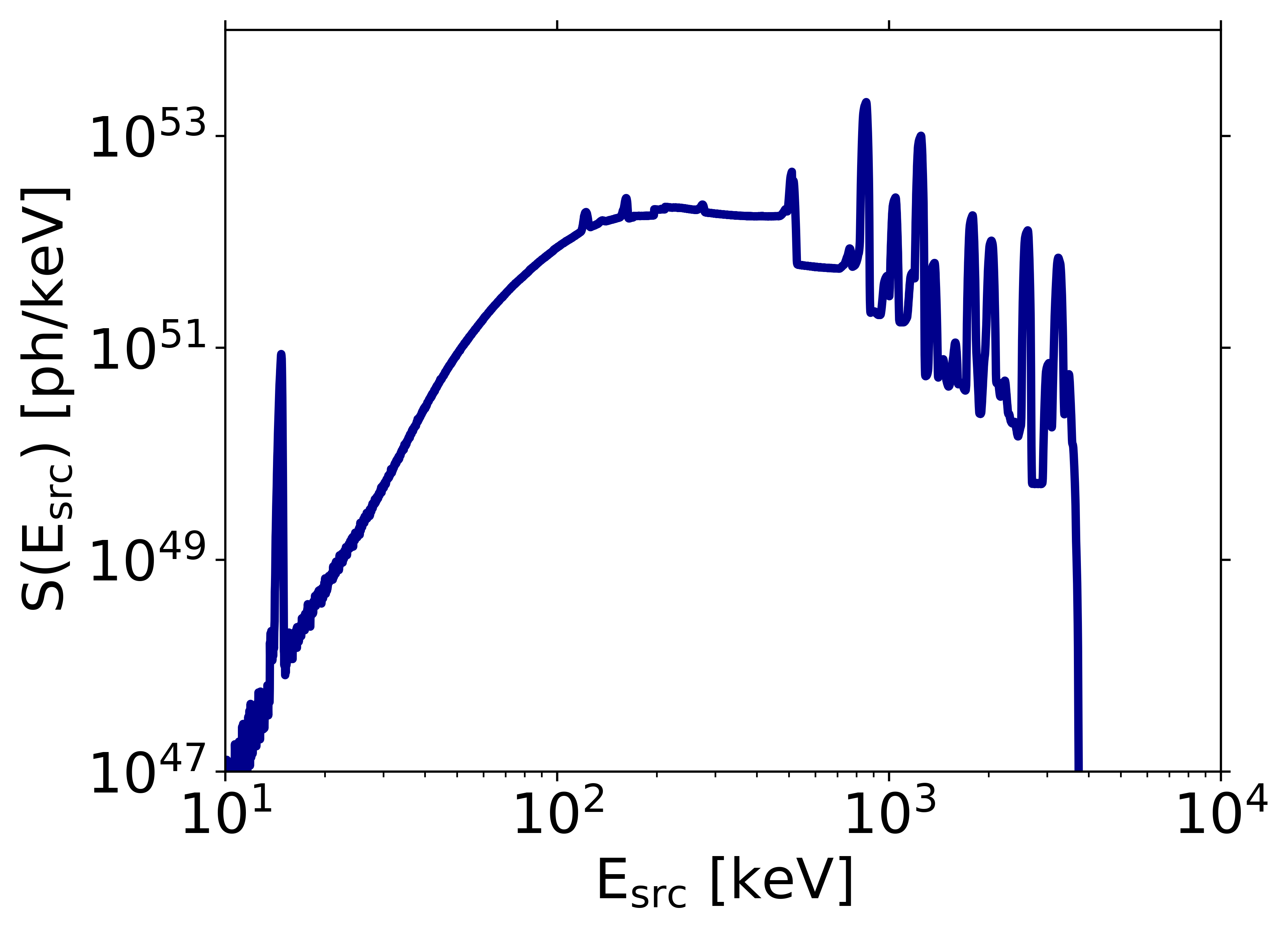}
    \caption{Differential photon spectrum of SN Ia in the source frame integrated over 400 days. It is constructed from the W7 model, showing the $\gamma$-ray lines and the X-ray continuum produced by the $^{56}$Ni decay chain. The emission line at 14.41 keV is due to the decay of $^{57}$Co to $^{57}$Fe. }
    \label{fig:SNspec}
\end{figure}

The SN Ia source spectrum is based on the famous W7 model \citep{1984ApJ...286..644N}. This model is selected because it closely resembles the observed spectrum.  In this study, we use the W7 model calculated by \citet{1990ApJ...360..626B}, shown in Figure \ref{fig:SNspec}. Their model starts with a 1.378 M$_{\odot}$ white dwarf (WD) that experiences a thermonuclear runaway propagating as subsonic deflagration with peak speeds of 30,000 km s$^{-1}$. This produces 0.58 M$_{\odot}$ of $^{56}$Ni and other elements, corresponding to an explosion energy of 10$^{51}$ ergs. A $\gamma$-ray transport code is used for a homologously expanding SN Ia to generate the W7 model spectrum. This spectrum is constructed from escaping $\gamma$-ray photons over an integration time of 400 days, as it accounts for 99.9\% of the total energy released. The X-ray continuum arises from Compton scattering of $\gamma$-rays, shifting to hard X-rays, and from photoelectric absorption. The broadening of lines is due to the Doppler broadening effect and optical depth effects that cause a blueshift in the centroid of the line during early times \citep{1989ApJ...341..401B}. 

\subsubsection{Star Formation Rate} \label{sssec: SFR}
We use the star formation rate density (SFRD) model from \citet{2014ARA&A..52..415M}, hereafter MD14. The functional form of this model is
\begin{equation}
    \dot\eta_{*}(z) = 0.015 \frac{(1+z)^{2.7}}{1 + (\frac{1+z}{2.9})^{5.6}}
    \label{eq:MDfunc}
\end{equation} where, $\dot\eta_*(z)$ is in units of $\mathrm{M_{\odot} \ yr^{-1} \ Mpc^{-3}}$. We note that recent James Webb Space Telescope (JWST) observations of $z >$ 9 galaxies have shown modification in the SFRD at higher $z$ values \citep{2024ApJ...976L..16M, 2024MNRAS.533.3222D}. Since the SN Ia population contributes primarily at $z \lesssim 6$, our results remain robust against the SFRD modifications at $z>9$. Thus, we use the MD14 model instead. 
\subsubsection{Delay Time Distribution} \label{sssec: DTD}
The DTD $\Phi(\tau)$ describes the probability density of the time delay $\tau$ between the birth of an SN Ia progenitor system and its thermonuclear explosion. The nature of the DTD depends on the progenitor system: either a single-degenerate (SD), i.e., the white dwarf accretes mass from the companion star, or a double-degenerate (DD), i.e., the merger of two white dwarfs. Constraints on the DTD from a comparison of measured cosmic SN Ia rates and empirical models \citep{2024A&A...689A.203P}, SN Ia rates from young and old galaxies \citep{2025A&A...698A.305M}, double white dwarf merger rates \citep{2018MNRAS.476.2584M}, and chemical evolution constraints \citep{2024ApJ...973...55D, 2024MNRAS.532.2331C} indicate that the DD channel is favored with a small contribution from the SD channel. For DD systems driven by gravitational-wave inspiral, both population synthesis calculations and observational constraints favor a power-law form $\Phi(\tau) \propto \tau^{-1}$  over delays ranging from 0.1 to 10 Gyr \citep{2008PASJ...60.1327T}. In this work, we adopt a power-law parameterization 
\begin{equation}
    \Phi(\tau) \propto \tau^{-\alpha}, \ \tau_{\mathrm{min}} \leq \tau \leq \tau_{\mathrm{max}} 
    \label{eq:DTD}
\end{equation}
where $\tau_{\mathrm{min}} = 0.1$ Gyr to $\tau_{\mathrm{max}} = 10$ Gyr. We test three representative cases of DTD by varying $\alpha\in[1, 0, -1]$ to illustrate shorter, intermediate, and longer delays, respectively. The case $\alpha = 1$ corresponds to the physically motivated DD channel scenario, whereas $\alpha = 0$ explores a mixture of shorter- and longer-delayed events in the population. 
The $\alpha = -1$ case is an intentionally exaggerated long-delay-weighted distribution, and its purpose is to serve as a limiting experiment highlighting how delayed explosions preferentially enhance high-energy spectral edges by suppressing contributions from high-redshift events. 

\subsection{SN Ia Differential Flux} \label{sec: Analysis steps}
We follow a procedure similar to \citet{1999ApJ...516..285W} and \citet{2023ApJ...950...29A} for computing the SN Ia differential flux. It is a complex convolution of the cosmic SFRD, DTD, cosmological expansion, and the source-frame emission spectrum. For an SN Ia exploding at redshift ($z$), the progenitor system must have formed at an earlier redshift ($z^{\prime}$) such that
\begin{equation}
    t(z) = t(z^{\prime}) + \tau 
\end{equation}
where $t$ is the cosmic time corresponding to its progenitor birth redshift ($z^{\prime}$) and explosion redshift ($z$), and $\tau$ is the delay time for the system to explode since its birth. The progenitor birth redshift $z^{\prime}$ is determined from its corresponding cosmic time $t(z^{\prime}) = t(z) - \tau$.  For a given
explosion redshift $z$, the contribution from all progenitor formation epochs is
obtained by integrating over allowable delays. This contribution can be accounted for in the form of the comoving volumetric SN Ia rate density ($R_{\mathrm{Ia}}(z) \ \mathrm{[  yr^{-1} \ Mpc^{-3}]}$) at that $z$ as
\begin{equation}
    R_{\mathrm{Ia}}(z) = k_{\mathrm{Ia}} \int_{\tau_{\mathrm{min}}}^{\tau_{\mathrm{max}}} \dot\eta_{*}(z^{\prime}) \ \Phi(\tau) \ d\tau
    \label{eq:SNIarate}
\end{equation}
In equation \eqref{eq:SNIarate}, $\dot\eta_{*}(z^{\prime}) \ \mathrm{[M_{\odot} \ yr^{-1} \ Mpc^{-3}]}$ is the MD14 SFRD evaluated at the progenitor birth redshift $(z^{\prime})$ determined implicitly through the cosmological time-redshift
relation for the adopted $\mathrm{\Lambda}$CDM cosmology.
$k_{\mathrm{Ia}} \ \mathrm{[M_{\odot}^{-1}]}$ is the normalization constant that represents the number of SN Ia explosions produced per unit stellar mass formed, after accounting for binaries, IMF and explosion efficiency. It is given by 
\begin{equation}
    k_{\mathrm{Ia}} = \zeta_{\mathrm{Ia}}\varepsilon_{\mathrm{Ia}}
\end{equation}
$\zeta_{\mathrm{Ia}}$ indicates the fraction of stars that will result in potential SN Ia progenitors guided by the Salpeter Initial Mass Function (IMF) \citep{1955ApJ...121..161S} and in units of $\mathrm{M_{\odot}^{-1}}$. The mass range is from $M_{\mathrm{min}} = 3 \ \rm{M_{\odot}}$ to $M_{\mathrm{max}} = 8 \ \rm{M_{\odot}}$.  
\begin{equation}
    \zeta_{\mathrm{SNIa}} = \frac{\int_{M_{\mathrm{min}}}^{M_{\mathrm{max}}} \xi_0 M^{-2.35} \ dM}{\int_{0.1 \ \rm{M_{\odot}}}^{100 \ \rm{M_{\odot}}} M \ \xi_0 \ M^{-2.35} \ dM}
    \label{eq:zeta_SNIa}
\end{equation}
$\varepsilon_{\mathrm{Ia}} = 0.062$ denotes the SN Ia efficiency fraction, which accounts for only those binary progenitor systems that can successfully result in an explosion \citep{2020ApJ...890..140S}. 
The differential flux is calculated over the observed energy range $0.1 - 7$ MeV and is given by 
\begin{multline}
    \frac{d^2N_{\gamma}}{dE_{\gamma}d\Omega} \mathrm{(ph \ cm^{-2} \ s^{-1} \ MeV^{-1} \ sr^{-1})} = \\ \frac{c}{4 \pi H_0} \int_{0}^{z_{\mathrm{max}}} \frac{R_{\mathrm{Ia}}(z)}{E(z)} S[E_{\mathrm{obs}}(1+z)] \ dz
    \label{eq:Diff_flux}
\end{multline}
where the $E(z)$ function accounts for the cosmological evolution of the Universe as described by 
\begin{equation}
    E(z) = \sqrt{\Omega_{\mathrm{m0}}(1+z)^{3} +\Omega_{\Lambda0}}
\end{equation}
and $S[E_{\mathrm{obs}}(1+z)]$ is the source-frame photon spectrum, which is being sampled according to the observed energy range and explosion redshift. 

\begin{figure*}
\begin{interactive}{js}{SNIa_conv_animation_pn1_taumax10Gyr.zip}
\includegraphics[width=1.02\textwidth]{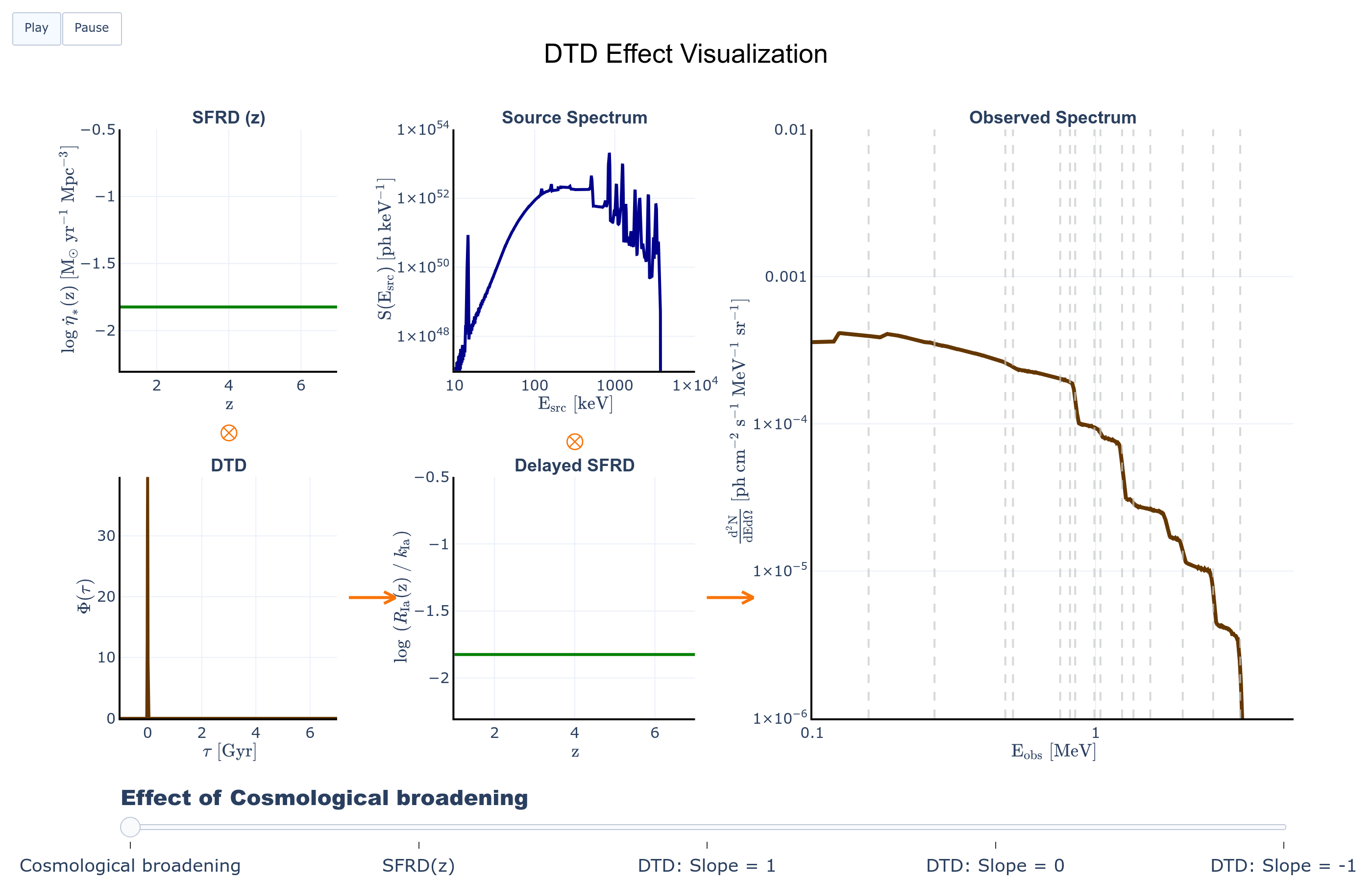}
\end{interactive}
\caption{Static version of interactive figure demonstrating the effect of each factor in the SN Ia differential flux integration. SFRD(z) (top left) and DTD (bottom left) are convolved to obtain the delayed SFRD (bottom middle), i.e., for SN Ia. This is further convolved with the source spectrum (top middle) for $z = $ 0 to 6 to obtain the differential observed spectrum (right). The grey dashed lines in it represent $\gamma$-ray lines from $^{56}$Ni decay chain. The interactive figure, available in HTML format, includes a bottom slider to show the effects of different ingredients. The slider will help visualize the variation in edge features in the output spectrum for different effects.} 
\label{fig:interactive}
\end{figure*}

Equation \ref{eq:Diff_flux} is integrated over the explosion redshift ($z$) = 0 to 6. We use $z = 6$ as the upper bound, which overlaps with the end of the reionization era, and binary systems forming at higher redshifts will rarely explode beyond this $z$ due to the associated time delay. This formulation ensures that the SFRD and the DTD are evaluated at the appropriate progenitor formation epoch, while all spectral and cosmological dimming terms are applied at the explosion redshift. Each quantity in the integration is evaluated at the epoch when the photons are emitted, i.e.,
when the SN Ia explodes. 
 
\subsection{SN Ia Rate Normalization} \label{bg_norm}
In \citet{2020ApJ...890..140S} and \citet{2023ApJ...950...29A}, the SN Ia rate $R_{\mathrm{Ia}}$, derived from SFRD and DTD, includes an $h^2$ ($h=H_0/100$) factor to match with the observed $R_{\mathrm{Ia}}$. For example, in \citet{2023ApJ...950...29A},  $R_{\mathrm{Ia}} \ \propto h^2  \zeta_{\mathrm{Ia}}\varepsilon_{\mathrm{Ia}} \sim 6.4\times \ 10^{-4}$.  On the other hand, in \citet{2024A&A...686A..11P}, $R_{\mathrm{Ia}}$ does not consider $h^2$ factor and instead, $R_{\mathrm{Ia}} \ \propto k \sim 8 \times 10^{-4}$. Here, $k$ represents the total number of SN Ia provided by a stellar population of unitary mass. The inclusion of the $h^2$ factor is ambiguous from these previous studies. \citet{Croton:2013mwa} explicitly describes the scenarios when the $h$ factor should be considered in the calculations.  Since the factor is already accounted for in the observed $R_{\mathrm{Ia}}$ and SFRD, including it in SFRD-derived $R_{\mathrm{Ia}}$ would double-count it. 

In this work, we instead normalize the SN Ia rate such that the resulting local ($z \simeq 0$) SN Ia rate matches
observational determinations, thereby avoiding spurious dependence on $h$. Specifically, the uncertainties in $k_{\mathrm{Ia}}$ can stem from uncertainties in  IMF derived $\zeta_{\mathrm{Ia}} \ [\mathrm{M_{\odot}^{-1}}] \approx (1-2) \times 10^{-2}$ and $\varepsilon_{\mathrm{Ia}}$. Thus, $k_{\mathrm{Ia}} \ [\mathrm{M_{\odot}^{-1}}]= \zeta_{\mathrm{Ia}} \varepsilon_{\mathrm{Ia}} \approx (6 \times 10^{-4} - 2 \times 10^{-3})$. We normalize such that it is approximately consistent with
\begin{multline}
    k_{\mathrm{Ia}} \ [M_{\odot}^{-1}] \sim \frac{R_{\mathrm{Ia}} (z = 0)}{\dot \eta_{*}(z = 0)} = \frac{(2.0 \pm 0.4) \times 10^{-5}}{0.015} \\\approx (1.3 \pm 0.3) \times 10^{-3}
\end{multline}
This procedure absorbs uncertainties in the IMF‑integrated progenitor fraction and
explosion efficiency into a single empirical normalization, and eliminates the need to
introduce an explicit $h^2$ factor, which would otherwise double‑count cosmological
scaling already present in observationally inferred rates.
All reported background intensities scale linearly with this normalization;
uncertainties at the ±20\% level do not affect the relative strength or location of
spectral edge features discussed below.  

\begin{figure*}[t]
    \centering    
    \includegraphics[width=0.8\textwidth]{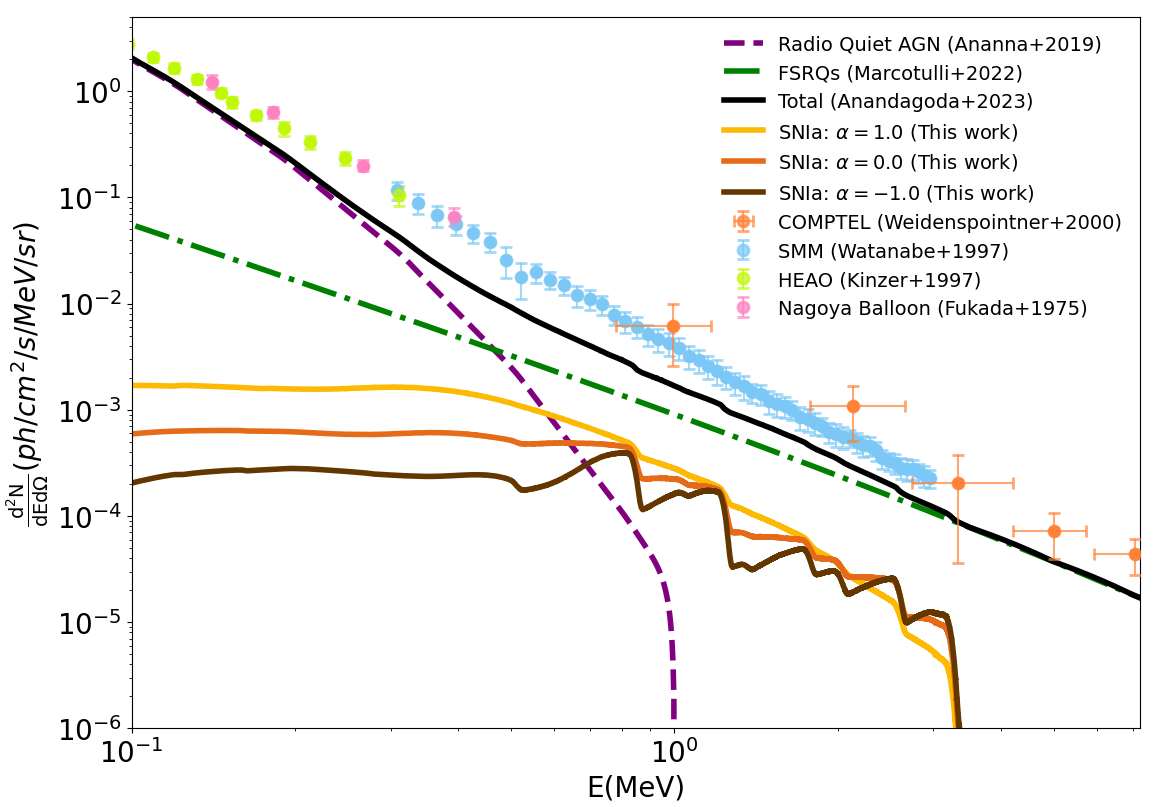}
    \caption{Diffuse MeV background and major source contributors, like Radio-Quiet AGN, FSRQs and SN Ia, for three $\alpha$ cases with the source spectrum as the W7 model (0.58 $\mathrm{M_{\odot}}$ of $\mathrm{^{56}Ni}$). The edge-like features are prominent in the $\alpha = -$1.0 case, i.e., events dominated by longer delays.}
    \label{fig:SNospec}
\end{figure*}

\section{Results} \label{sec: Results}

To study the impact of each ingredient and its interplay in the observed spectrum, we introduce each factor separately in the complex convolution and demonstrate it in Figure \ref{fig:interactive}. This method reveals important information about how the DTD's nature affects the features observed in the spectrum. 

\begin{enumerate}
    \item \uline{Effect of cosmological broadening}: For a given $S(E_{\mathrm{src}})$ and $E(z)$ factor, with a uniform SFRD and a nearly zero delay, we see that the $\gamma$-ray lines in the source frame are broadened in the observed spectrum due to the cosmological effects. This is illustrated in step 1 of the slider in Figure \ref{fig:interactive}.
    \item \uline{Effect of SFRD}: Incorporating the $S(E_{\mathrm{src}})$, the $E(z)$ factor, a nearly zero delay, and an evolving SFRD, step 2 of the slider illustrates that the observed spectrum has broadening of $\gamma$-ray lines and leaves a reflection of the shape of the SFRD model. 
    \item \uline{Effect of DTD slopes}: For three cases of $\alpha$ in PL DTD and keeping the remaining factors same, we see that the nature of these signatures varies with $\alpha$ values as depicted in steps 3, 4 and 5 of the slider. A detailed description of each $\alpha$ case is included in the subsequent section. 
\end{enumerate}

\subsection{Impact of DTD on Line Edges} \label{ssec:DTD_vary} 
\begin{figure}[ht]
    \centering
    \includegraphics[width=0.93\columnwidth]{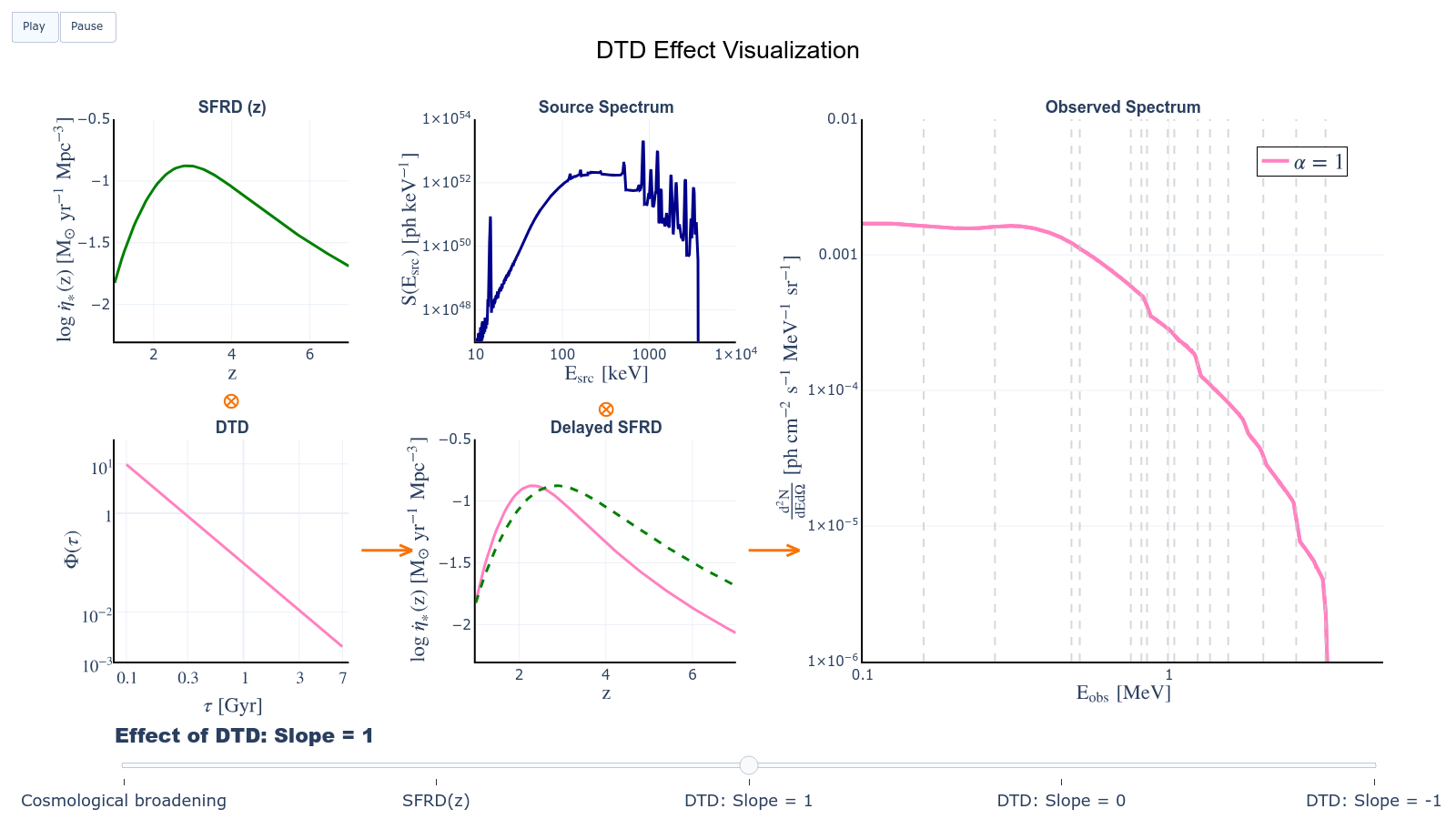}
    \caption{Effect of DTD on observed spectrum with $\alpha=1$}
    \label{fig:intplot_alpha_p1}
\end{figure}

\begin{figure}
    \centering
    \includegraphics[width=0.93\columnwidth]{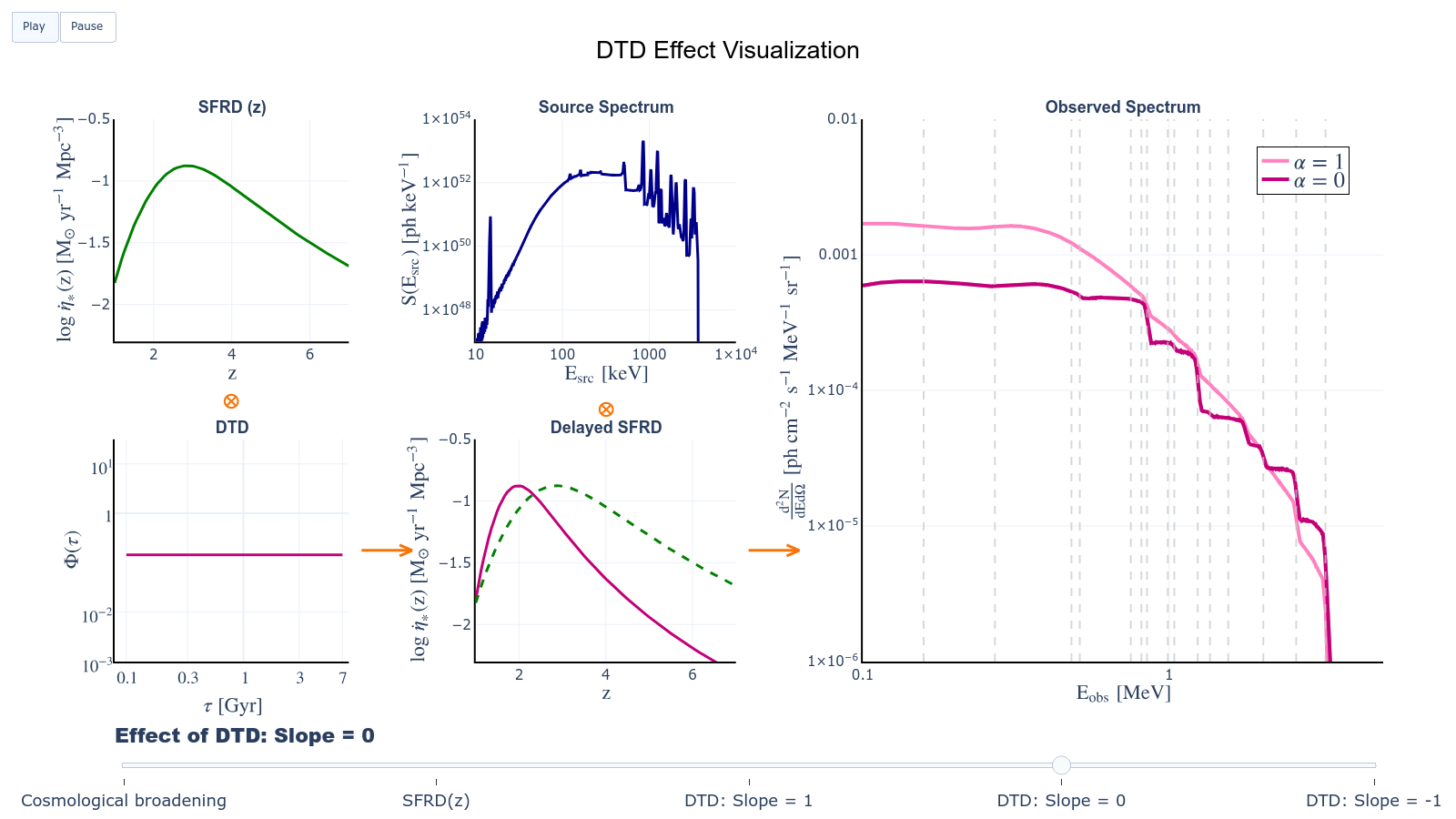}
    \caption{Effect of DTD on observed spectrum with $\alpha=0$}
    \label{fig:intplot_alpha_0}
\end{figure}

\begin{figure}
    \centering
    \includegraphics[width=0.93\columnwidth]{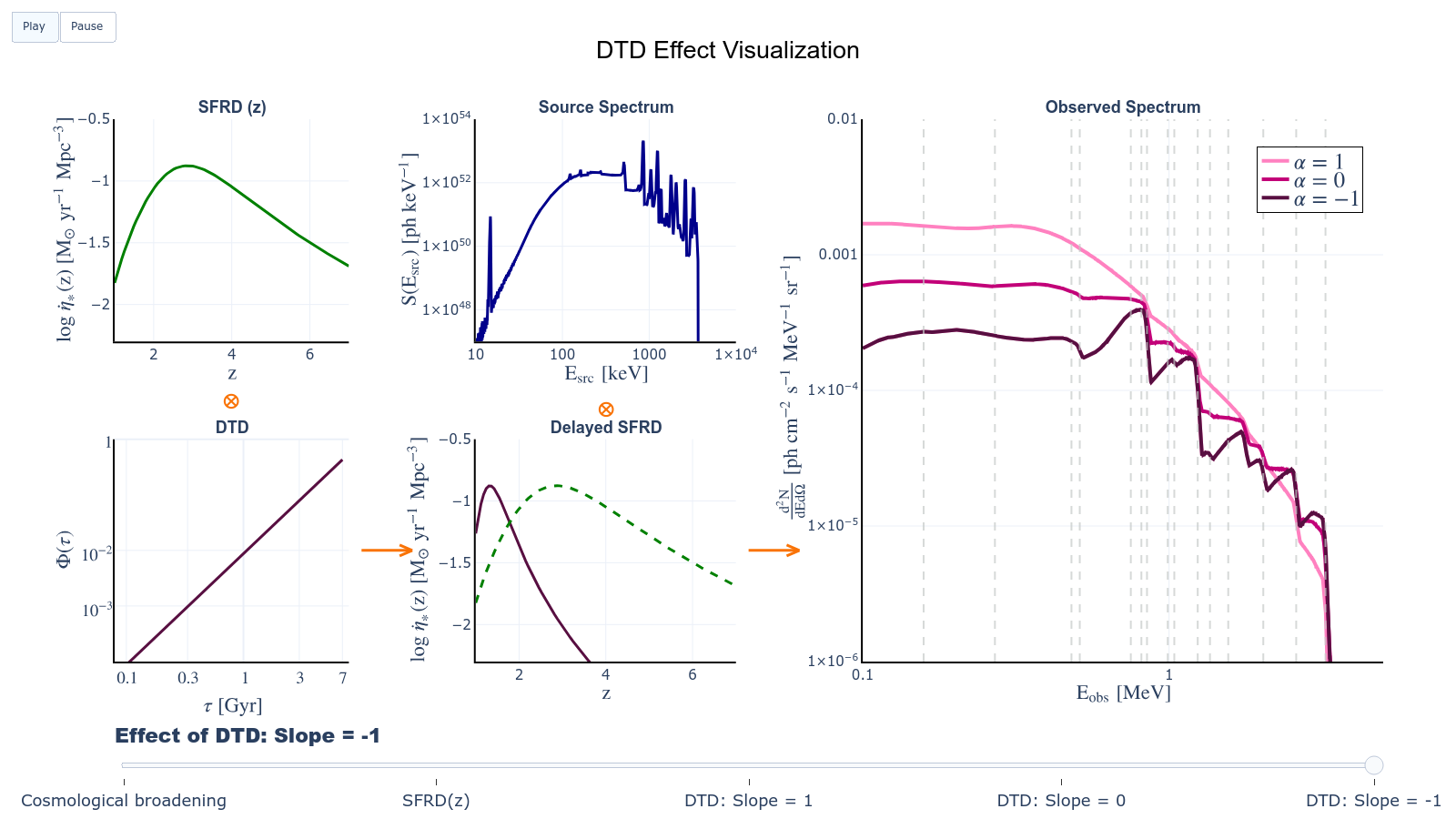}
    \caption{Effect of DTD on observed spectrum with $\alpha=-1$}
    \label{fig:intplot_alpha_n1}
\end{figure}

Varying the slope $\alpha$ of the DTD modifies the redshift distribution of SN Ia explosions
relative to the peak of the SFRD, as can be seen in the bottom middle panel for steps 3, 4 and 5 of Figure \ref{fig:interactive}. Distributions weighted toward longer delays shift the
SN Ia rate toward lower redshifts, thereby reducing the contribution of highly redshifted
events to the observed spectrum. As a consequence, emissions associated with narrow
$\gamma$‑ray lines in the source frame manifest as sharper, more pronounced edge‑like
features near the intrinsic line energies. Figure \ref{fig:interactive} illustrates that, as the transition from $\alpha = 1$ (short delays) to $-1$ (long delays) occurs, the SN Ia rate distribution shifts towards lower $z$ relative to the peak of the SFRD. This shift is inversely reflected in the observed spectrum, i.e.,  for $\alpha = -1$, increased low-$z$ contribution causes prominent edges at higher $E_{\mathrm{obs}}$. The snapshots from Figure \ref{fig:interactive} for the three $\alpha$ cases are also presented in Figures \ref{fig:intplot_alpha_p1}, \ref{fig:intplot_alpha_0} and \ref{fig:intplot_alpha_n1} of Section \ref{sec:Appendix}. 

This behavior is most clearly seen near the 847 keV $^{56}$Co line, where Compton‑scattered continuum emission in the source spectrum is relatively weak. Figure \ref{fig:SNospec} showcases an enlarged version of the impact of DTD scenarios on the observed spectrum. While the effect is exaggerated for $\alpha = -1$, we find that the physically motivated $\alpha = 1$ case retains detectable contrast between short- and long- delay‑weighted scenarios, demonstrating that MeV spectral edges provide a complementary probe of the SN Ia delay‑time distribution.

Although the existence of cosmological line-edge features in the diffuse $\gamma$-ray background has been studied previously, their sensitivity to the SN Ia DTD has not been fully explored. Here, using modern SFRD measurements, updated SN Ia $\gamma$-ray source templates, and explicit DTD parameterizations, we revisit the effect and show that the diffuse $\gamma$-ray background may offer a potential new avenue for constraining SN Ia progenitor physics.   

\subsection{Impact of $^{56}$Ni Mass on Line Edges} \label{ssec:Ni56mass_vary}
\begin{figure*}[ht!]
    \centering
    \includegraphics[width=0.45\textwidth]{SN1a_diff_flux_PLDTD_MNi56_vary.png}
    \includegraphics[width=0.45\textwidth]{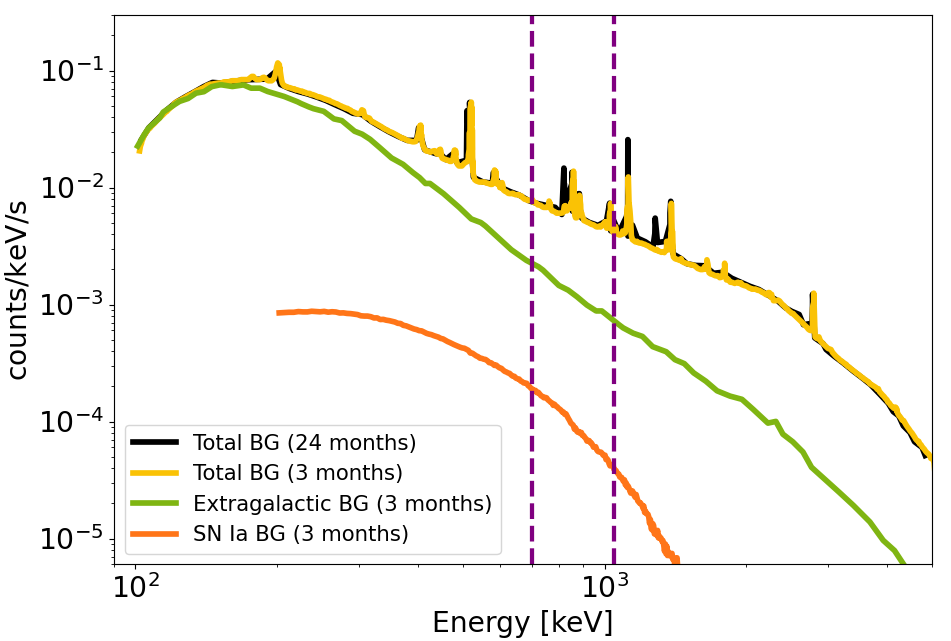}
    \caption{Left panel: Observed spectrum for different $^{56}$Ni masses. Right panel: Black, yellow, green, and orange solid simulated curves indicate the 24-month total (including instrumental effects), the 3-month total,  extragalactic, and SN Ia COSI background, respectively. The pink-dashed vertical lines highlight the region near the 847 keV edge feature.} 
    \label{fig:SNIa_Ni56mass_COSIsim}
\end{figure*}

Various type Ia explosion models with different $^{56}$Ni mass and explosion energy are listed in \citet{2014ApJ...786..141T}. We tested four models: pdd54 (pulsating delayed detonation), hed6 (He-detonation), W7 (Fit best to SN Ia lightcurve and spectra) and w7dt (delayed detonation with extra $^{56}$Ni of 0.18 M$_{\odot}$) with 0.17, 0.26, 0.58 and 0.76 M$_{\odot}$ masses, respectively. For the $\alpha=1$ case, we note that the higher $^{56}$Ni mass in the source spectrum results in a higher SN Ia differential flux as indicated in the left panel of Figure \ref{fig:SNIa_Ni56mass_COSIsim}. The increase in Ni56 mass only affects the normalization, not the edge features of the model SNIa background spectrum, as shown in the left panel of Figure \ref{fig:SNIa_Ni56mass_COSIsim}. This normalization change is relatively negligible when compared with the other model background curves and observed data points in Figure \ref{fig:SNospec}. The three $\alpha$ curves in Figure \ref{fig:SNospec} is calculated for the source spectrum as W7 model. Hence, the total model background still does not match the observations, leaving a persistent gap in the MeV range regardless of the $^{56}$Ni mass. 

\section{Edge features from COSI's perspective} \label{sec: COSI_sim}
Due to strong spectral edge signatures around 1 MeV (specifically at 847 keV) in the observed spectrum and its connection to DTD, we test its detectability with COSI, an upcoming MeV mission with 20 times better energy resolution than the COMPTEL telescope. We simulate the SN Ia differential flux spectrum for the $\alpha = 1$ for the DD channel, using the Medium Energy Gamma-ray Astronomy Library (MEGAlib) \citep{2006NewAR..50..629Z}, which serves as the basis for all COSI-related simulations. To process MEGAlib output, we use cosipy, a Python library for high-level data analysis \citep{Martinez-Castellanos:2023gse}. 

The MEGAlib simulation requires a source file with a COSI Small Explorer (SMEX) mass model (v12) to set up the geometry, and an SN Ia differential flux-observed spectrum as input. The simulation time is 3 months, with the beam set to FarFieldIsotropic. Since the SNIa background is a component of the extragalactic background, we assume it to be isotropic with respect to the detector. Hence, we used an isotropic beam, consistent with the no-orientation file, in the simulation. This does not account for Earth's occultation and passage through the South Atlantic Anomaly (SAA), making it a simple simulation that illuminates the detector isotropically. For these input settings, MEGAlib's Cosima simulates the events caused by incident photons, including interaction sites and deposited energies. MEGAlib's Revan then performs the event reconstruction and outputs a .tra file containing reconstructed photon information. The MEGAlib output is processed using cosipy (in HDF5 format) to generate a binned spectrum over the 3-month simulation. 

This SN Ia background, simulated for COSI's case, is then compared with the 3-month COSI-simulated extragalactic and total backgrounds. The background simulations were produced as part of COSI Data Challenge 3\footnote{The COSI Data Challenges can be found at:  https://github.com/cositools/cosi-data-challenges} \citep{2021arXiv210213158Z, Martinez-Castellanos:2023gse, karwin_2026_20602657}. We also include the total background extrapolated for a 2-year COSI mission \citep{2026ApJ...997..284G} for comparison. The 3-month simulation would still be a valid comparison, as the source count rates do not change. The right panel of Figure \ref{fig:SNIa_Ni56mass_COSIsim} shows that the simulated SN Ia background displays smoothed
nucleosynthesis signatures, though a mild edge is still retained around 847 keV due
to COSI's fine energy resolution. The comparison clearly shows that the SN Ia curve is an order of magnitude below the extragalactic background and is already dominated by instrumental effects in the total background. 

We estimate the significance of this 847 keV edge relative to the no-edge SNIa folded-spectrum for a 2-year COSI mission using a short calculation under ideal circumstances. For exposure time $T$, counts $N_i = r_i*\Delta E*T$, where $r_i$ is the corresponding background rate (counts keV$^{-1}$  s$^{-1}$) and $\Delta E$ is the energy bin under consideration. The data counts, i.e., when the SNIa edge is present, and the null hypothesis, i.e., when the edge is absent, are given as 

\begin{equation}
    \begin{aligned}
        P_i &= N_{edge,i} + N_{BG,i} \\
        Q_i(A_{BG}) &= N_{noedge,i} + A_{BG}N_{BG,i}
    \end{aligned}
\end{equation}
$N_{edge,i}$ is the response-folded SNIa spectrum, and $N_{noedge,i}$ is an approximate smooth SNIa spectrum constructed by fitting the regions outside the edge defined by the $\sim 830-900$ keV region. This is used as the SNIa spectrum with no edge feature around 847 keV as an approximation. $A_{BG}$ is the systematic uncertainty in the overall background normalization. The likelihood ratio for Poisson data counts \citep{Cowan:2010js, Conway:2011in} is calculated as follows: 
\begin{align}
    \Lambda(A_{BG}) &= -2 ln \mathcal{L} =  2 \Sigma_i \left[ P_i - Q_i + Q_i ln\left(\frac{Q_i}{P_i}\right) \right] \notag \\ 
      &+ \left( \frac{A_{BG} - 1}{0.10}\right)^2 
      \label{eq: Likelihood_ratio}
\end{align}
The second factor in $\Lambda(A_{BG})$ is introduced as a Gaussian penalty corresponding to 10\% uncertainty in total background normalization. To calculate the expected significance, $A_{BG}$ is varied until the no-edge SNIa spectral model best matches the edge-containing spectrum. The square root of the resulting $\Lambda_{min}$ corresponds to the significance for detecting the edge relative to the smooth no-edge SNIa spectrum, given the total background. In an ideal scenario with no total background uncertainty, the result yields 2.6$\sigma$ for a 2-year exposure time. For a more realistic scenario of 10\% background normalization uncertainty, i.e., $A_{BG} = 1 \pm 0.10$ and the same exposure time, this significance reduces to 2.1$\sigma$, making it difficult for COSI to detect in its proposed lifetime due to the dominant instrumental background. 
The above calculation assumes that the spectral shape of the total background and the SNIa response-folded spectrum is perfectly known. Uncertainties related to energy calibration, detector response, time-dependent evolution, activation line amplitudes, slope or curvature are not included. Furthermore, the 2-year simulation time of these spectra is treated as exposure time in the count calculation. In reality, the instrument's uptime should be properly accounted for, which can further reduce the edge significance.

\section{Discussion and Conclusion} \label{sec: Discussion & Conclusion}
In this study, we demonstrated that the signatures of $^{56}$Ni nucleosynthesis produced during the SN Ia explosion are sensitive to the nature of DTD and are revealed in the SN Ia background spectrum. We use a W7 model source spectrum consistent with observations, the MD14 SFRD model, and a power-law DTD to estimate SNIa differential flux. The $\alpha=1$ scenario matches reasonably well with the SN Ia background spectrum observed in \citet{2023ApJ...950...29A}. Furthermore, using an interactive figure, we demonstrate the effect of each ingredient in the complex convolution of the SN Ia background spectrum. We test how changing the slope of the power-law DTD impacts the edge features in the spectrum. The tests are analogs of a physically motivated DD scenario, i.e., closer to the short-, intermediate-and long-delay cases with slopes of 1, 0 and $-1$, respectively.  For the first time, we show that the increase in delayed events exhibits stronger features in the background spectrum, as can be seen in the $\alpha = -1$ case. This sensitivity of background to the delay time can serve as an alternative diagnostic tool to probe the nature of the DTD and provide hints about the SN Ia progenitor system. Most prominently, the 847 keV line can serve as a testbed for these DTD studies, as it leaves the most significant imprint given the low X-ray continuum at high source-frame energies. 

Multiple diagnostic methods, such as measuring host-galaxy rates, double white-dwarf merger rates, SN Ia rates, and chemical evolution, have cleared the fog around this progenitor system puzzle to a considerable degree. Different methods favor either a DD channel, a mixed DTD of DD and a small contribution from SD systems, or SD models. To cover these broad DTD varieties, we first test the influence of edges from a simple power-law perspective, a widely used model for DD systems. We also test the detectability of these features using simulations for the upcoming COSI mission. Even though a mild edge is retained at 847 keV in simulations due to COSI's fine energy resolution, the total background is significantly higher than the estimated SN Ia contribution to the MeV background. Hence, the significance of edge with respect to the no-edge smoothed SNIa spectrum is only 2.1$\sigma$ as discussed in Section \ref{sec: COSI_sim}. Thus, it is unlikely that COSI will detect these nucleosynthesis signatures, given its high instrumental background and the lower flux sensitivity required for their detection.       

To quantify the requirements for a precise diffuse MeV spectrometer, we consider two cases for significant detection: the exposure required at the same COSI background, and the reduction in the total background needed in a 2-year exposure time and the same SNIa-folded signal strength. For the exposure time case, the counts and significance are proportional to $T$ and $\sqrt{T}$, respectively. This implies that an exposure time of 4 years is needed for a 3$\sigma$ detection and 11 years for a 5$\sigma$ detection, while retaining the 10\% systematic uncertainty in the total background. If the background is reduced by a factor $R$ (i.e., $N_{BG}' = N_{BG}/R$), then significance scales as $\sqrt{R}$. For a 3$\sigma$ and a 5$\sigma$ detection, an approximate reduction factor of 2$\times$ and 6$\times$ relative to COSI background would be needed. These estimates are based on the assumption that the background spectrum is well known and has a 10\% normalization uncertainty. We assume COSI's background remains constant over the exposure time, which is another simplification, as the background rate changes with exposure time due to the activation build-up. The sensitivity of the precise diffuse spectrometer to such signatures would be possible with:\begin{itemize}
    \item COSI-like high energy resolution of 0.7\% near 1 MeV from high-purity germanium detectors. This will preserve the broad change in slope around the 847 keV edge.
    \item MAMBO-like low instrumental background enabled by a background-subtraction technology, roughly 2$\times$ and 6$\times$ reduction relative to COSI total background for 3 and 5$\sigma$ detection.
    \item Longer exposure times of $\sim 4$ and 11 years for a 3 and 5$\sigma$ detection if background reduction is difficult.
    \item Refined background modeling and larger grasp (i.e., a greater effective area paired with a wide field of view) to minimize the systematic and statistical uncertainties. These upgrades will bring us a step closer to the optimistic scenario of 10\% systematic uncertainty in background.
\end{itemize}
With these improvements, next-generation spectrometers could
be capable of detecting the cosmological nucleosynthesis signatures from SN Ia
and potentially discriminating between broad DTD scenarios. These features can be used to their full potential only when combined with SN Ia rate measurement methods. 

\section*{Acknowledgements}
This research used, in part, resources on the Palmetto Cluster at Clemson University under National Science Foundation awards MRI 1228312, II NEW 1405767, MRI 1725573, and MRI 2018069. The views expressed in this article do not necessarily represent the views of NSF or the United States government.
We also acknowledge Clemson University for its generous allotment of computing time on the Palmetto Cluster. We thank the anonymous referee for their helpful comments.

N.~S.~K. and D.~S.~B. acknowledge that this research was supported in part by the Clemson University Doctoral Dissertation Completion Grant.
The work of C.~M.~K. was supported by a grant from the Simons Foundation International [SFI-MPS-SSRFA-00012817].
\software{This work benefited from the following software: 
\textsc{Scipy} \citep{2020SciPy-NMeth}, \textsc{Matplotlib} \citep{Hunter:2007}, \textsc{MEGAlib} \citep{2006NewAR..50..629Z}, \textsc{cosipy}\citep{Martinez-Castellanos:2023gse}.}

\bibliography{SNIa}{}
\bibliographystyle{aasjournal}
\let\pagebreak\relax
\section{Appendix}
\label{sec:Appendix}

\end{document}